\documentclass[a4paper,onecolumn,11pt,unpublished]{quantumarticle}
\pdfoutput=1
\usepackage[utf8]{inputenc}
\usepackage[english]{babel}
\usepackage[T1]{fontenc}
\usepackage{amsmath}
\usepackage{amssymb}
\usepackage{amsthm}
\usepackage{graphicx}
\usepackage{booktabs}
\usepackage{listings}
\usepackage{hyperref}

\AtBeginDocument{\normalfont\selectfont}

\newtheorem{lemma}{Lemma}

\newcommand{\code}[1]{\texttt{#1}}
\newcommand{\GF}{\mathrm{GF}(2^{128})}
\newcommand{\Hmin}{H_{\infty}}
\newcommand{\us}{\,\mu\mathrm{s}}

\begin{document}

\title{EMS: an entropy microservice management system for attested multi-source randomness}

\author{Ziqing Guo}
\email{zguo@lightriderinc.com}
\affiliation{Light Rider Inc.}
\author{Anthony Lawrence}
\email{alawrence@lightriderinc.com}
\affiliation{Light Rider Inc.}

\maketitle

\begin{abstract}
  It is well known that random bits close to uniform can be extracted from
  an imperfect source, provided that the source contains somewhat more
  unpredictability, measured by its min-entropy, than the number of bits
  taken out.
  In this paper we describe the Entropy Microservice Management System
  (EMS), a service that applies this principle to several quantum and
  classical sources of randomness at once.
  EMS collects samples from the sources, checks them with continuous health
  tests, and releases $m$ random bits once the min-entropy credited to the
  collected samples reaches $m + 160$ bits.
  Each response comes with a digitally signed receipt that names the sources
  used and the credited min-entropy, so that the origin of the bits can be
  checked later.
  We show that, when the samples of several sources are combined in a way
  that keeps each of them recoverable, the combined input is at least as
  unpredictable as the best single source.
  As an application, we obtain a simple rule for how many bytes to take from
  each source so that one uncompromised source is sufficient.
  We also report measurements of the running service: the time spent on
  each step of a 32-byte request (about $10\us$ to produce the bits and
  $28\us$ to sign the receipt with a conventional signature scheme, or
  $0.82$\,ms with a post-quantum scheme), the min-entropy credited for seven
  combinations of sources, a check of 1000 consecutive outputs of the public
  randomness beacon of the service, and samples taken with error-detecting
  codes on a 54-qubit superconducting quantum processor.
\end{abstract}
\suppressfloats[t]

\section{Introduction and results}
\label{sec:intro}

A randomness service delivers bytes that a client uses as secret values, for
example as cryptographic keys.
Two properties are of interest to such a client: the unpredictability of the
bytes given the information available to other parties, and a record of how
the bytes were produced that can be checked later.
The first property is quantified by the min-entropy
$\Hmin(X|E) = -\log_2 p_{\mathrm{guess}}(X|E)$ of the bytes $X$ given side
information $E$, where $p_{\mathrm{guess}}$ is the probability that the best
strategy with access to $E$ guesses $X$.
The role of the entropy available at key generation in deployed systems is
documented in Ref.~\cite{heninger2012}.

Quantum measurements are a natural input for such a service, since their
outcomes are not determined before the measurement~\cite{herrero2017}, and
device-independent protocols certify this from the observed
statistics~\cite{pironio2010,bierhorst2018}.
In practice a client reaches a quantum generator through a network interface
operated by a third party.
Several aspects of this setting inform the design of EMS, the Entropy
Microservice Management System developed at Light Rider.
The behaviour of a source may change over time.
A single source concentrates trust in one vendor, one transport and one
firmware.
Statistical tests characterise the output distribution of a source, while
its entropy is a property of the generating process~\cite{barak2005}.
Sources have limited rates: the public beacon of the National Institute of
Standards and Technology (NIST) emits one pulse per
minute~\cite{nistir8213}, and time on a quantum processor is billed per job.
Finally, a client may wish to audit a response after the fact, and the
record may be verified years after issue, when signature schemes based on
discrete logarithms are affected by quantum
algorithms~\cite{shor1997,bernstein2017}.

\begin{figure}[t]
  \centering
  \includegraphics[width=\columnwidth]{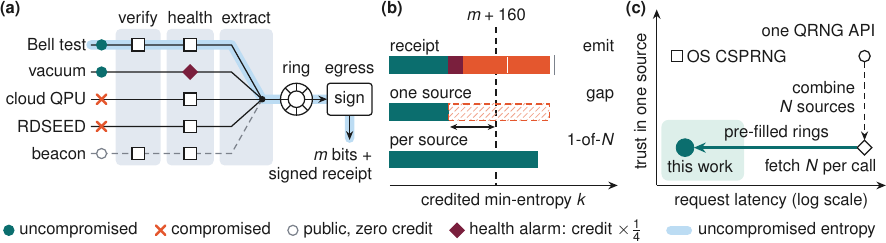}
  \caption{(a)~Data plane: one wire per source and one block per pipeline
    stage. Signature checks apply where an upstream proof exists, and health
    tests apply to each source; an alarm (diamond) multiplies the credit of
    that source by $1/4$. The band follows the contribution of one
    uncompromised source to the output.
    (b)~Accounting (Eq.~\eqref{eq:gate} and Lemma~\ref{lem:single}): the
    receipt records the sum of the credits, with zero credit for the public
    source (grey tick), and output is released when the sum reaches
    $m + 160$. If one source is uncompromised, its own credit may lie below
    $m + 160$ by the indicated gap; when each source is sized according to
    Eq.~\eqref{eq:persource}, the credit of one source reaches $m + 160$.
    (c)~Design choices, schematic: combining $N$ sources distributes the
    trust placed in a single source, and pre-filled rings reduce the latency
    of fetching the sources per call. The filled marker indicates that the
    response carries a signed receipt.
    Abbreviations: QPU, quantum processing unit; RDSEED, the read-seed
    processor instruction; OS CSPRNG, cryptographically secure pseudorandom
    number generator of the operating system; QRNG API, quantum random
    number generator reached through an application programming interface.}
  \label{fig:overview}
\end{figure}

EMS addresses these aspects with one data plane and one record format,
illustrated in Fig.~\ref{fig:overview}~(a).
Each source runs as a collector process whose samples pass signature
verification, continuous health tests and extraction before they enter
shared-memory pools.
A request is served either from a pool through a deterministic random bit
generator, or by combining named sources directly.
Each response carries a receipt that names the contributing sources, the
credited min-entropy, the health state and the serve time.
The receipt is signed with the Edwards-curve signature scheme
Ed25519~\cite{bernstein2012} or with ML-DSA-65~\cite{fips204}, a parameter
set of the module-lattice-based digital signature algorithm (ML-DSA), which
is a post-quantum scheme.

The amount of output is governed by the following accounting rule,
illustrated in Fig.~\ref{fig:overview}~(b).
Source $i$ is assigned a rate $H_i$ in bits per byte, and a contribution of
$b_i$ bytes is credited $\lfloor b_i H_i \rfloor$ bits.
The service releases $m$ output bits when the credited min-entropy $k$ of the
contributions absorbed since the last release satisfies
\begin{equation}
  k = \sum_i \lfloor b_i H_i \rfloor \ge m + 160 .
  \label{eq:gate}
\end{equation}
Here, the constant 160 is the term $2\log_2(1/\varepsilon)$ of the leftover
hash lemma~\cite{ill1989,hill1999} for $\varepsilon = 2^{-80}$, see
Section~\ref{sec:accounting}.
The rates $H_i$ are constants fixed by offline assessment
(Table~\ref{tab:credits}), and the credited value is recorded on the receipt.

For a request that names $N$ sources, the sum in Eq.~\eqref{eq:gate} runs
over the contributions of the named sources.
This corresponds to the situation in which each contribution attains its
credit.
A further property is of interest when some of the sources may be known to,
or influenced by, another party: the output should remain close to uniform
as long as one contribution attains its credit.
Throughout this paper a source is called uncompromised if its output attains
the credited min-entropy conditioned on the information $E$ of other parties
and is traceable to its declared process through its provenance record, and
compromised otherwise.
The following Lemma gives a sufficient condition for this property.

\begin{lemma}
  \label{lem:single}
  Let $X_0,\dots,X_{N-1}$ be random byte strings with an arbitrary joint
  distribution, let $E$ be side information, and let $\mathrm{enc}$ be an
  injective map on $N$-tuples of byte strings.
  Then
  \begin{equation}
    \Hmin\bigl(\mathrm{enc}(X_0,\dots,X_{N-1})\,\big|\,E\bigr)
      \ge \max_{u}\, \Hmin(X_u|E) .
    \label{eq:single}
  \end{equation}
\end{lemma}

In words Lemma~\ref{lem:single} reads: if the contributions are absorbed
into the extractor in a form from which each of them can be recovered, then
the extractor input is at least as hard to guess as the best single
contribution, whatever the values of the remaining contributions are.
It is well known that the min-entropies of independent sources
add~\cite{chor1988,barak2006}.
Lemma~\ref{lem:single} instead makes no assumption on the remaining sources
and yields the credit of one source.
Together with Eq.~\eqref{eq:gate} it gives the following sizing rule: the
output is covered by the credit of a single uncompromised source $u$ when
\begin{equation}
  b_u H_u \ge m + 160 \quad \text{for each } u \text{ with } H_u > 0 .
  \label{eq:persource}
\end{equation}
For a 32-byte request and the rates of Table~\ref{tab:credits} this
corresponds to 53 bytes from the Bell-test beacon, 84 bytes from a cloud
quantum processor and 104 bytes from the read-seed processor instruction
RDSEED.

Lemma~\ref{lem:single} refers to an injective encoding.
The implementation provides three combiners, called sum-product, polynomial
evaluation and cascade, which process the contributions before the final
hash.
The first two act blockwise on elements of the finite (Galois) field
$\GF$ with $2^{128}$ elements, and their dependence on
the individual contributions is described by the following Lemma.

\begin{lemma}
  \label{lem:combiners}
  Let $e_i \in \GF$ denote one block of source $i$, with $i = 0,\dots,N-1$.
  \begin{enumerate}
    \item[(i)] For $N = 2$ the sum-product pair is an injective function of
      $e_0$ for each fixed $e_1$, and of $e_1$ for each fixed $e_0$.
    \item[(ii)] For $N \ge 3$, $e_{N-2} = 0$ and $e_{N-1} = 1$, the
      sum-product pair equals $(0,1)$ for all values of
      $e_0,\dots,e_{N-3}$.
    \item[(iii)] For polynomial evaluation with coefficients
      $c_0 = \dots = c_d = 0$, the value is $0$ at each evaluation point.
  \end{enumerate}
\end{lemma}

Here, the sum-product combiner computes, per block, the field sum
$s = \sum_i e_i$ and the product defined by $p_0 = e_0$ and
\begin{equation}
  p_i = p_{i-1}\, e_i + e_i , \qquad i = 1,\dots,N-1 ,
  \label{eq:sp}
\end{equation}
and absorbs the pair $(s\,p_{N-1} + s,\; p_{N-1})$ into the hash.
Polynomial evaluation treats the blocks of source 0 as the coefficients
$(c_0,\dots,c_d)$ of a polynomial and each block $x$ of the remaining
sources as an evaluation point, and absorbs $\sum_l c_l x^l$.
The cascade derives a seed from source 0 by hashing and hashes each further
source together with the running seed.

In words Lemma~\ref{lem:combiners} reads: for two sources the sum-product
combiner preserves each contribution, while for three or more sources, and
for polynomial evaluation, there are input values for which the combined
blocks are independent of the other contributions.
In the cascade each contribution enters through a hash evaluation with a
256-bit output, so that the corresponding credit is $\min(b_u H_u, 256)$
when the hash is modelled as a random function.
Absorbing each contribution verbatim and length-prefixed next to the
combined blocks makes the absorbed string injective in each contribution,
and Lemma~\ref{lem:single} then applies to the three combiners alike.
Our aim in Section~\ref{sec:msx} is to prove the two Lemmas, to describe the
combiners, and to compare Lemma~\ref{lem:combiners} with the implementation.

The measurements of Section~\ref{sec:meas} give the following picture.
The hand-off between pipeline and server takes $32$\,ns per 256-byte record,
and the entropy handling of a 32-byte request takes between $4$ and
$10\us$.
The receipt signature takes $28\us$ with Ed25519 and $0.82$\,ms with
ML-DSA-65, so that the receipt accounts for the larger part of the
per-request cost.
The receipts of the deployed service reproduce Eq.~\eqref{eq:gate} for seven
source sets, 1000 consecutive pulses of the public beacon verify against the
published key, and sampling through error-detecting codes on a 54-qubit
processor gives syndrome statistics that differ from those of uniformly
random readout.

The remaining sections are organised as follows.
Section~\ref{sec:services} relates EMS to existing randomness services and
Section~\ref{sec:open} lists open problems.
Section~\ref{sec:accounting} describes the accounting,
Section~\ref{sec:msx} multi-source extraction and the proofs,
Section~\ref{sec:service} the service itself, and Section~\ref{sec:meas}
the measurements.
For completeness, we provide short usage examples in the appendix; the
Python client is distributed as the \code{lightrider} package (version 1.5.2
at the time of writing), and TypeScript and Rust clients are kept in the
same repository as the service.

\section{Randomness services}
\label{sec:services}

\begin{table}[tbp]
  \centering
  \small
  \begin{tabular}{@{}lllll@{}}
    \toprule
    Service & Output & Sources & Record & Entropy claim \\
    \midrule
    Operating system                   & private & local pool & none & no \\
    Single quantum generator           & private & one device & none & no \\
    NIST beacon~\cite{nistir8213}      & public  & one operator & signed, chained pulse & no \\
    Bell-test beacon~\cite{kavuri2025} & public  & one experiment & traceable hash chains & certified bound \\
    Threshold beacon~\cite{drand}      & public  & $t$ of $n$ operators & threshold signature & no \\
    This work                          & private & $N$, mixed type & signed receipt & credited $k$ \\
    \bottomrule
  \end{tabular}
  \caption{Qualitative comparison of randomness services. Output is private
    when the bytes are delivered to one client and public when they are
    broadcast; this work additionally broadcasts a public beacon
    (Section~\ref{sec:beacon}). The record is the one attached to each
    response, and the last column states whether it contains a quantitative
    entropy claim; the bound of the Bell-test beacon
    is device-independent.}
  \label{tab:compare}
\end{table}

In Refs.~\cite{nistir8213,kavuri2025,drand} randomness is provided as a
public beacon, and Table~\ref{tab:compare} places EMS among these and other
existing options.
An operating-system generator is fast and private, and its output carries no
record of origin.
A single quantum generator behind a network interface adds a physical
origin, with the trust placed in one device and its operator.
Public beacons provide signed and chained records~\cite{nistir8213}, and the
Bell-test beacon provides a device-independent bound on the unpredictability
of its pulses~\cite{bierhorst2018,kavuri2025}.
Beacon output is public by construction and serves purposes other than key
generation.
Threshold beacons distribute the trust over a quorum of operators and are
also public~\cite{drand}.
EMS provides private output from several sources of mixed type together with
a per-response record of the credited entropy.
It consumes two of the beacons as inputs and credits them according to what
other parties can read (Section~\ref{sec:accounting}).
Two of the design choices are illustrated in Fig.~\ref{fig:overview}~(c).

The setting of multi-source requests is that of extraction from several
independent sources with partial
min-entropy~\cite{chor1988,barak2006} and, physically, of randomness
amplification~\cite{colbeck2012,kulikov2026}.
The comparison in Table~\ref{tab:compare} is qualitative and is not meant as
a ranking of physical guarantees.
A device-independent protocol bounds the information of other parties from
observed statistics~\cite{pironio2010,bierhorst2018}, and verification of a
remote quantum device can rest on computational
assumptions~\cite{kahanamoku2022}.
The credits in EMS are assessed constants, and the receipt is the signed
statement of the operator.
It would be interesting to know whether receipts can be linked to
certificates of this kind for a larger set of sources.

\section{Open problems}
\label{sec:open}

Lemma~\ref{lem:single} does not make a statement about the rates $H_i$
themselves.
The rates are assessed constants (Section~\ref{sec:accounting}), and the two
in-house devices await independent estimation according to NIST Special
Publication (SP) 800-90B~\cite{sp80090b}.
It is an open problem how to connect the credit recorded on a receipt to a
certificate that a third party can verify for sources other than the
beacons, which publish their output.

A second open problem concerns the combiners.
Lemma~\ref{lem:combiners} describes their dependence on individual blocks,
and an analysis of the algebraic part in the setting of independent
sources~\cite{barak2006,bourgain2004} remains to be carried out.
The implementation sizes the draw by the summed credit
(Eq.~\eqref{eq:draw}), and enforcing Eq.~\eqref{eq:persource} on the server
together with absorbing the raw contributions is planned.

A third open problem concerns the extractor.
The deployed extractor is the extendable-output hash function SHAKE-256
(Secure Hash Algorithm Keccak)~\cite{fips202}, which is analysed in the
random-oracle model, while the leftover hash lemma applies to 2-universal
families.
Running a Toeplitz-matrix extractor beside SHAKE-256 would allow a
comparison of the two within one deployment.

Finally, the component measurements of Section~\ref{sec:meas} exclude
network and storage, and the encoded quantum samples come from single jobs
of 100 shots for which shot order is not available.
An end-to-end latency distribution under load and per-shot results from the
processor would complement them.

\section{Entropy accounting}
\label{sec:accounting}

We consider the following setting.
Other parties may know or influence a subset of the sources, read public
channels, and hold a quantum computer in the future.
The host that runs the pipeline and the server, and the receipt signing key,
are taken to be under the control of the operator.
The aims are that delivered bytes stay close to uniform given the
information of other parties while at least one contributing source is
uncompromised, and that a receipt describes the response that was served.

A randomness extractor maps a long input with partial min-entropy to a
shorter output that is close to uniform.
The leftover hash lemma~\cite{ill1989,hill1999} quantifies the trade: for a
2-universal family $\{h_s\}$~\cite{carter1979} with seed $S$ independent of
$X$, if $\Hmin(X|E) \ge k$ then the $m$-bit output $h_S(X)$ is within
statistical distance $\varepsilon$ of uniform given $S$ and $E$ whenever
\begin{equation}
  m \le k - 2\log_2\frac{1}{\varepsilon} .
  \label{eq:lhl}
\end{equation}
The bound remains valid when $E$ is a quantum system~\cite{tomamichel2011},
which is relevant when the source is itself a quantum device.
EMS fixes $\varepsilon = 2^{-80}$, so that Eq.~\eqref{eq:lhl} takes the form
of Eq.~\eqref{eq:gate}.
The same rule is applied in the C pipeline and in the Rust server, and the
credited value is recorded on the receipt as
\code{input\_min\_entropy\_bits}.

Two extractors implement the same contract.
The first is a Toeplitz-matrix hash, a 2-universal
family~\cite{krawczyk1994} to which Eq.~\eqref{eq:lhl} applies directly.
The second, which is the one used in the deployed pipeline, is
SHAKE-256~\cite{fips202} over length-prefixed records.
SHAKE-256 is a sponge function rather than a 2-universal family, and its use
as an extractor is based on modelling the sponge as a random oracle, which
is supported up to $2^{256}$ queries for its 512-bit
capacity~\cite{bertoni2008}; hash modes have been analysed as extractors
under related idealisations~\cite{dodis2004}.
In this model a party limited to $q$ queries distinguishes the output from
uniform with advantage at most $q\,2^{-k}$.
Applying Eq.~\eqref{eq:gate} to the SHAKE-256 path is thus an accounting
convention that carries the 160-bit margin of the leftover hash lemma over
to the hash-based extractor.

NIST SP~800-90B~\cite{sp80090b} separates two activities, and EMS follows
this separation.
The entropy claim of a source is established offline from raw captures.
Continuous health tests then run on each sample to detect departure from the
claim.
The repetition count test raises an alarm when one value repeats
$C = 1 + \lceil -\log_2\alpha / H \rceil$ times in a row, and the adaptive
proportion test raises an alarm when the first value of a window recurs more
often than the claim allows; both are set to a false-alarm rate
$\alpha = 10^{-6}$.
The two activities are complementary.
A pseudorandom stream with a known seed is statistically balanced, and its
entropy is that of the seed, which is why generator architectures base their
entropy claims on an assessment of the
source~\cite{barak2005,dodis2013}.
Accordingly, runtime measurement acts in one direction in EMS: an alarm of
either test multiplies the rate of the affected source by $1/4$, and a
composite quality score is reported on receipts.

\begin{table}[tbp]
  \centering
  \small
  \begin{tabular}{@{}lc@{}}
    \toprule
    Source type & $H_i$ \\
    \midrule
    Bell-test beacon (CURBy-Q)        & 7.95 \\
    Quantum Light device              & 7.80 \\
    Vacuum-noise generator (ANU, QiSpace) & 7.50 \\
    Quantum generator, endpoint device & 7.30 \\
    Classical beacon generator (CURBy-RNG) & 6.50 \\
    Hardware generator                & 6.00 \\
    Cloud quantum processor           & 5.00 \\
    Processor instruction (RDSEED)    & 4.00 \\
    Public beacon (NIST)              & 0 \\
    \bottomrule
  \end{tabular}
  \caption{Credited min-entropy rates $H_i$ in bits per byte. The rates are
    constants fixed at assessment time. A health-test alarm multiplies the
    rate of the affected source by $1/4$. CURBy denotes the Colorado
    University Randomness Beacon with its quantum (Q) and classical
    random number generator (RNG) feeds, ANU the service of the Australian
    National University, and RDSEED the read-seed processor instruction.}
  \label{tab:credits}
\end{table}

The rates $H_i$ are listed in Table~\ref{tab:credits}, and each of them
follows from what has been established about the source class.
A loophole-free Bell test certifies randomness without assumptions about the
internals of the measurement devices~\cite{bierhorst2018}, and the Colorado
University Randomness Beacon (CURBy) delivers such output with a traceable public
record~\cite{kavuri2025}; its credit is the closest to full entropy.
Homodyne vacuum-fluctuation generators have a quantified extractable
min-entropy conditioned on classical side
information~\cite{symul2011,haw2015}, and devices of this class reached
through a remote interface are credited below the Bell-certified rate.
The raw source of the Intel processor generator was assessed to carry
substantial min-entropy~\cite{hamburg2012}; since the source and its
conditioner are internal to the processor, RDSEED is credited half its
output width.
Raw superposition measurements on a cloud superconducting processor show
bias and temporal drift~\cite{tamura2020}, and cloud processors are credited
at a comparable distance from full entropy.
The rates of the two in-house devices derive from internal characterisation
(Section~\ref{sec:open}).

Public beacons contribute diffusion and are credited zero.
The NIST beacon~\cite{nistir8213} publishes its pulses, so that its bytes
are known to all parties.
A similar consideration applies, with a delay, to the Bell-test beacon.
The certification bounds the unpredictability of a pulse at generation time,
and the pulse is subsequently published on a hash chain.
With respect to a party that reads the chain at serve time, the secrecy of
those bytes rests on the other inputs of the extractor.
The credit in Table~\ref{tab:credits} assumes consumption before
publication; a deployment that considers such a party can credit the beacon
feed at zero or combine it with a source that is not published.

Two details keep the rule consistent across the code base.
First, the constants are mirrored in the C extractor and in the Rust
multi-source path, so that both credit a given byte identically.
Second, the streaming pipeline credits unknown and simulated sources one bit
per byte so that development pools can fill, whereas the multi-source path
credits simulated sources zero and returns an error for a request whose
sources all carry zero credit.

Requests served from a pool pass through a deterministic random bit
generator (DRBG).
EMS uses HMAC-DRBG, the construction based on the keyed-hash message
authentication code (HMAC), with the Secure Hash Algorithm
SHA-512~\cite{sp80090a}.
The role of the generator is to bound the rate at which pool
entropy is consumed and to give each output a lineage, since each reseed
produces an identifier that is recorded on receipts.

\section{Multi-source extraction}
\label{sec:msx}

A client can name between two and eight registered sources and a combiner.
The server pulls a fresh contribution from the ring of each named source,
combines the contributions without the bit generator, and records the
combiner and the source set on the receipt.

The combiners parse each contribution into little-endian 16-byte elements of
$\GF$ with reduction polynomial $x^{128}+x^7+x^2+x+1$, and absorb their
result into SHAKE-256 after a domain label and the identifier and length of
each source.
Sum-product and polynomial evaluation are defined in
Section~\ref{sec:intro}.
Sum-product is motivated by sum-product estimates in finite
fields~\cite{bourgain2004}, the tool behind the first explicit extractors
for a constant number of independent sources~\cite{barak2006}.
The cascade chains seeded extraction: a 32-byte seed is derived from source
0 with SHAKE-256, each further source is hashed together with the running
seed to give the next seed, and each stage seed is absorbed.

The server sizes the draw so that the summed credit satisfies
Eq.~\eqref{eq:gate}.
For a request of $m/8$ bytes over sources with rates $H_i$ it pulls
\begin{equation}
  b = \max\Bigl(\tfrac{m}{8},\; 64,\;
      \Bigl\lceil \frac{m+160}{\sum_i H_i} \Bigr\rceil \Bigr)
  \label{eq:draw}
\end{equation}
bytes from each source.
As an example, for a 32-byte request over a hardware generator, a cloud
processor and a public beacon, Eq.~\eqref{eq:draw} gives $b = 64$ and
$k = 704$.
The cloud processor alone contributes $320$ of these bits, compared with
$m + 160 = 416$, which is the gap shown in Fig.~\ref{fig:overview}~(b);
Eq.~\eqref{eq:persource} corresponds to $b = 84$ for this set.

We now prove the two Lemmas of Section~\ref{sec:intro}.

\begin{proof}[Proof of Lemma~\ref{lem:single}]
  Consider a strategy that guesses $\mathrm{enc}(X_0,\dots,X_{N-1})$ from
  $E$ with probability $p$.
  Since $\mathrm{enc}$ is injective, the guessed value determines a tuple,
  and its component $u$ is a guess of $X_u$ that is correct whenever the
  original guess is correct.
  Hence
  $p_{\mathrm{guess}}(X_u|E) \ge
  p_{\mathrm{guess}}(\mathrm{enc}(X_0,\dots,X_{N-1})|E)$ for each $u$.
  Taking $-\log_2$ and the maximum over $u$ gives Eq.~\eqref{eq:single}.
\end{proof}

Note that the proof makes no reference to the distribution of the remaining
contributions, which may therefore depend on $E$ and on $X_u$.
In the implementation the absorbed string consists of the domain label, the
identifier and length of each source and the combined blocks, so that the
encoding is injective when the combined blocks are an injective function of
the contributions.

\begin{proof}[Proof of Lemma~\ref{lem:combiners}]
  (i) For $N = 2$, Eq.~\eqref{eq:sp} gives $p_1 = e_1 (e_0 + 1)$ and the
  pair $(s\,(p_1 + 1),\, p_1)$ with $s = e_0 + e_1$.
  For fixed $e_1 \neq 0$ the map $e_0 \mapsto p_1$ is a bijection, and for
  $e_1 = 0$ the pair equals $(e_0, 0)$.
  For fixed $e_0 \neq 1$ the map $e_1 \mapsto p_1$ is a bijection, and for
  $e_0 = 1$ the pair equals $(1 + e_1, 0)$.
  (ii) Eq.~\eqref{eq:sp} gives $p_{N-2} = p_{N-3}\cdot 0 + 0 = 0$ and
  $p_{N-1} = 0 \cdot 1 + 1 = 1$, so the pair is $(s + s,\, 1) = (0, 1)$ in
  characteristic 2.
  (iii) The sum $\sum_l c_l x^l$ vanishes for vanishing coefficients.
\end{proof}

We compared Lemma~\ref{lem:combiners} with the implementation.
Over 1000 uniformly random draws of the remaining sources, the inputs of
(ii) and of (iii) each gave a single distinct 32-byte output, while three
uniformly random sources gave 1000 distinct outputs.
The cascade gave 1000 distinct outputs in each of these cases.
The constant streams of (ii) and (iii) are also seen by the per-batch health
checks at ingest: the zero stream raises the repetition count alarm and the
unit stream lies outside the bit-balance bound, so that such batches are
held back before they reach a source ring.
In the current implementation the cascade is thus the combiner to which
Lemma~\ref{lem:single} applies for $N \ge 3$, up to the 256-bit width of
its stage seeds, and the three combiners are classified as experimental.

\section{The service}
\label{sec:service}

\subsection{Pipeline}

Each source runs as a collector process that emits length-prefixed Protocol
Buffers records containing the source identifier and type, the raw bytes, a
monotonic sequence number, a provenance reference that an auditor can
resolve, and the upstream signature when one exists.
Under back-pressure collectors hold records rather than dropping them, and
raw entropy is kept in memory rather than persisted.

The records flow through a WaterSlide pipeline~\cite{waterslide} whose
custom stages are six processors written in C (C99 standard): two upstream
signature verifiers (an Ed25519 hash chain for the Bell-test beacon and
Rivest-Shamir-Adleman signatures with probabilistic signature scheme
padding, RSA-PSS, for the NIST beacon), the SP~800-90B health tests, a rolling quality score over a
64\,KiB window per source (1\,KiB is 1024 bytes and 1\,MiB is 1024\,KiB),
SHAKE-256 extraction into 2048-bit blocks under
Eq.~\eqref{eq:gate}, and the pool writer.
A built-in Bloom-filter stage deduplicates on source and sequence.
The pipeline definition is a nine-line text file, which makes the processing
order a reviewable artefact.
The alternatives considered were a stream processor on the Java virtual
machine, a telemetry router,
a message broker and a custom Rust pipeline.
An event-at-a-time engine with first-class per-key state matches the
per-sample semantics of entropy processing; the engine is maintained as a
fork.

The health processor computes the adaptive-proportion cutoff from the exact
binomial distribution, as the standard specifies.
The quality score combines bit balance, a Shannon estimate and a $\chi^2$
$p$-value over byte frequencies into a value between 0 and 100, halved for
each health-test alarm.

\subsection{Shared-memory rings}
\label{sec:rings}

The hand-off from the C pipeline to the Rust server is a single-producer,
single-consumer ring~\cite{lamport1977} in shared memory of the Portable
Operating System Interface (POSIX).
The file starts with a 4\,KiB header holding a magic value, the capacity and
two 64-bit cursors, each padded to its own cache line; the payload has
power-of-two capacity, 16\,MiB by default, and records carry a 4-byte length
prefix.
The writer stores the payload, issues a fence and publishes the head cursor
with release ordering; the reader loads it with acquire ordering.
The layout is defined once in Rust and exported as a C header, so that the
pipeline writes the same memory the server reads.
The mapping uses 2\,MiB huge pages when the host provides them and the
\code{mlock} system call otherwise.

A Unix socket, a stream store and a file pool were the alternatives.
The ring involves no system call per record, and each pool has one reader,
so that scale-out is by further instances.
There is one ring per quality tier, which keeps the tiers independent of
each other's consumers, and one ring per source for multi-source requests.
Two small sidecar files per source carry a byte counter and the current
quality and health flags with a 120\,s freshness bound.
The server reads them on the request path, so that the receipt is produced
without a database query.

\subsection{Serving and receipts}

A single-pool request maps a policy to a tier pool and draws from an
HMAC-DRBG instance personalised with the request.
The generator reseeds from the ring after $2^{20}$ calls or $2^{30}$ output
bytes, which is below the limits of NIST SP~800-90A~\cite{sp80090a}, and returns
an error beyond either threshold.
Each reseed chains a 16-byte identifier, computed by hashing the previous
identifier with the fresh seed, onto the receipts of that epoch.
A reseed takes $5\us$ (Section~\ref{sec:cost}).
The same request logic is exposed over a representational state transfer
(REST) interface, the WebSocket protocol and the QUIC transport protocol.
Multi-source requests follow Section~\ref{sec:msx} and record
\code{none (direct multi-source extract)} as the generator.

A receipt is a signed record of one response.
It names the request, the contributing sources, the pool, the extractor, the
credited input min-entropy, the output length, a quality score, the health
flags, the generator lineage and the serve time in nanoseconds.
A receipt is thus the signed statement of the server about these facts at
serve time.
The signed message is the receipt serialised in JavaScript Object Notation
(JSON) with recursively sorted
keys and the signature field removed, and the three client libraries and the
dashboard verify the same bytes.
Note that the serve time is a 64-bit nanosecond count, which exceeds the
exact integer range of JavaScript numbers, so the browser client keeps the
raw response body for verification.

On the multi-source path the two health flags of the receipt are set to
constant values in the current implementation, since health gating for that
path takes place at ingest, before a batch enters a source ring.
The live health signal on those receipts is the quality score, taken as the
minimum over the named sources.

\subsection{Post-quantum signatures and transport}
\label{sec:pq}

Receipts are audit records that may be verified years after issue, which is
the situation considered in the migration to post-quantum
signatures~\cite{bernstein2017}.
ML-DSA-65 is a lattice-based scheme standardised by NIST in 2024 and is not
known to be affected by Shor's algorithm~\cite{shor1997}.
The signer is selected by one configuration value, and both schemes sign the
same canonical bytes.
ML-DSA-65 increases the public key from 32 to 1952 bytes and the signature
from 64 to 3309 bytes; with hexadecimal encoding, a receipt naming three
sources grows from 693 to 7185 bytes.

The confidentiality of the delivered bytes in transit is treated
separately.
QUIC connections negotiate a hybrid key exchange that combines the
elliptic-curve Diffie-Hellman function X25519 with
ML-KEM-768~\cite{fips203}, a parameter set of the module-lattice-based
key-encapsulation mechanism (ML-KEM), so that the session key depends on
both.

\subsection{Error behaviour}

When a condition for serving is not met, the service returns an error rather
than bytes of lower credit.
An empty pool returns status 503 of the Hypertext Transfer Protocol (HTTP).
A generator that has not been seeded from a ring returns an error, and the
operating-system generator is not used as a substitute.
A multi-source request returns an error when a named source has no live
stream, since bytes from a shared pool would not be independent
contributions of the named sources, and when all named sources carry zero
credit.

The same approach applies at ingest.
Collectors distinguish transient faults, which they retry under exponential
back-off, from persistent ones, on which they disable the source through the
control plane and record the reason.
For sources reached through an application programming interface (API) the
criterion is an authentication or not-found status.
For local devices it is the end of the back-off schedule of that collector.
A disabled source is shown on the dashboard together with its reason.

\subsection{Custom pools and asynchronous verification}
\label{sec:verify}

An operator can define a pool as a set of two to eight registered sources
and a combiner.
Requests to such a pool reuse the multi-source path, and the receipt names
the pool.

Batch statistical suites complement the continuous tests.
The continuous tests respond to a change in a source within seconds on the
raw stream; the batch suites assess the extracted output of one pool over a
large sample.
A verification job draws its sample through the public request interface of
the pool rather than from the rings, so that the tested bytes are served
output of the pool, receipts included, and are consumed by the test.
The suites are a Shannon estimate and an order-2 R\'enyi estimate over at
least 1\,MiB, the Dieharder battery~\cite{dieharder} over at least 32\,MiB,
and the NIST statistical test suite~\cite{sp80022} over at least 16\,MiB.
A suite whose tool or sample volume is unavailable is reported as not
passed.
Jobs are database rows claimed with row-level locking and a heartbeat, which
gives crash-safe pickup within the database that also stores the verdicts.

\subsection{Public beacon}
\label{sec:beacon}

The server can broadcast a bounded slice of one pool as a public randomness
beacon in the format tradition of the NIST beacon~\cite{nistir8213}.
Each period, 10\,s by default, it draws 64 bytes from a pool and publishes
the 512-bit value
\begin{equation}
  \mathrm{SHAKE256}(\ell \,\|\, \mathrm{id} \,\|\, n \,\|\, t \,\|\,
    o_{n-1} \,\|\, |d| \,\|\, d) ,
\end{equation}
where $\ell$ is a domain label, $n$ the pulse index, $t$ the timestamp,
$o_{n-1}$ the previous output and $d$ the drawn bytes.
Four rules keep the beacon consistent with the accounting.
The draw is destructive, so that a published byte is not also served
privately.
The published value is a hash image of the draw.
Beacon output is public and is credited zero if it is ingested again.
A reserve floor lets the beacon skip a period when the pool level is low,
which gives priority to private requests.
Pulses are signed with the receipt key and verify against the same public
key.

\subsection{Quantum processors as sources}
\label{sec:qpu}

The simplest quantum source applies a Hadamard gate to each qubit and
measures.
The outcome is uniformly random for an ideal device, and bias and drift on
current hardware~\cite{tamura2020} are the reason for the credit assigned in
Table~\ref{tab:credits}.
The statistical tests act on the resulting bit stream.

Sampling through an error-detecting code adds a check with physical content.
The collector prepares each block of data qubits in an encoded state and
measures the data qubits in the computational basis.
For a Calderbank-Shor-Steane (CSS) code~\cite{steane1996} the $Z$-type
stabiliser parities of that final readout are
deterministic in the code space, so that a non-zero syndrome flags a fault
in that block and shot, independently of the value of the logical bit.
The supported designs are the three-qubit repetition code, the distance-3
rotated surface code on nine data qubits~\cite{fowler2012}, the seven-qubit
Steane code~\cite{steane1996}, and the five-qubit
code~\cite{laflamme1996}, which is a non-CSS code and is used in
detection mode under a computational-basis readout.
For the surface code the logical state is $|{+}\rangle_L$, prepared from
$|0\rangle_L$ by a transversal Hadamard and a rotation of the data grid
realised as a network of SWAP gates, and the logical $Z$ readout is one random bit
per block per shot.
Blocks are classified as clean (zero syndrome), corrected (the syndrome of a
single-qubit $X$ error) or dropped.
The circuits use data qubits and a final readout, without ancilla qubits or
mid-circuit measurements (Section~\ref{sec:notes}).

The syndrome serves as a health signal.
It indicates that the device executed a circuit with the stabiliser
structure of the intended one; a bound on the information of other parties,
as provided by a Bell test, is a separate matter.
Its value is operational: it is a per-sample, physically motivated test in
addition to the stream statistics.

The platform also executes client circuits on the same processors through a
proxy that holds one provider credential on the server and issues its own
API keys.
The client library provides a circuit builder over 28 primitive gates,
client-side expansion of composite gates, and a text format in the style of
Stim~\cite{gidney2021}.

\subsection{Testing}

The Rust core carries 55 unit and integration tests covering generator
determinism and reseed thresholds, the behaviour below the gate of
Eq.~\eqref{eq:gate}, combiner determinism and diffusion, receipt round trips
and the rejection of altered receipts for both signature schemes.
The Python collectors and client carry 88 test functions.
The C processors build in a stub mode that needs no WaterSlide installation,
so that they can be unit tested in isolation.
Cross-language agreement is checked for the receipts: the deployment smoke
test verifies ML-DSA-65 receipts produced by the Rust signer with the Python
client.
The combiner tests check determinism and diffusion on random inputs; the
inputs of Lemma~\ref{lem:combiners} are evaluated separately
(Section~\ref{sec:msx}).

\subsection{Design notes}
\label{sec:notes}

Statistical batteries run as asynchronous jobs.
Applied to a 4096-byte sample from a live vacuum-noise source, a Shannon
estimate took $0.23$\,ms and the SP~800-90B batch check took $1.6$\,ms, with
a most-common-value min-entropy estimate of $7.25$ bits per byte and a
Shannon estimate of $7.95$.
Dieharder is designed for gigabyte streams and rewinds a 4\,KiB file more
than $10^6$ times, which introduces a periodicity into its long-range tests.
The batteries therefore run with the minimum sample sizes of
Section~\ref{sec:verify}.

Encoded modes decode from the final readout.
On the hardware available to us, repeated measurement and reset cycles
affected the protected state more than the single-error events they
address, so that the syndrome is computed from the final readout.

Batches are assembled under a disclosed fixed-seed permutation.
The interface to the quantum processor aggregates results into counts, and
the order-sensitive health tests then assess the outcome distribution.
Per-shot result memory would add temporal information.

Receipts report the quality score and the credited entropy separately.
The quality score tracks the measured condition of the contributing stream
with the lowest score, while the credit grows with the number of
contributing sources (Section~\ref{sec:additivity}).

\section{Measurements}
\label{sec:meas}

\subsection{Component costs}
\label{sec:cost}

\begin{table}[tbp]
  \centering
  \small
  \begin{tabular}{@{}lr@{}}
    \toprule
    Operation & Median \\
    \midrule
    Ring, write and read 256\,B & 32\,ns \\
    Extract, 1\,KiB to 256\,B & $4.2\us$ \\
    Extract, 1\,MiB to 256\,B & 2.9\,ms \\
    Sum-product, $3\times64$\,B to 32\,B & $4.5\us$ \\
    Polynomial, $3\times64$\,B to 32\,B & $8.1\us$ \\
    Cascade, $3\times64$\,B to 32\,B & $3.9\us$ \\
    Sum-product, $3\times4$\,KiB to 256\,B & 0.24\,ms \\
    Polynomial, $3\times4$\,KiB to 256\,B & 37\,ms \\
    Cascade, $3\times4$\,KiB to 256\,B & $39\us$ \\
    DRBG generate, 32\,B & $9.9\us$ \\
    DRBG generate, 4\,KiB & $73\us$ \\
    DRBG reseed, 64\,B seed & $5.2\us$ \\
    Receipt sign, Ed25519 & $28\us$ \\
    Receipt verify, Ed25519 & $46\us$ \\
    Receipt sign, ML-DSA-65 & 0.82\,ms \\
    Receipt verify, ML-DSA-65 & 0.22\,ms \\
    \bottomrule
  \end{tabular}
  \caption{Component costs of the core library on one core. Extract is
    SHAKE-256 with accounting; the three combiners take three sources; the
    32-byte DRBG call is personalised with the request; $3\times64$\,B
    denotes three contributions of 64 bytes. Each entry is
    the median over 31 batches of the mean time per call. The interquartile
    range is below 13\% of the median for each row except the ring (17\%)
    and the 4\,KiB cascade (21\%). Receipt operations include canonical
    serialisation.}
  \label{tab:bench}
\end{table}

Table~\ref{tab:bench} reports the cost of each step of the serving path,
measured on the core library in isolation.
The host is a virtual machine with four cores of an AMD EPYC 9354P and
15\,GiB of memory running Linux 5.15; the code was built with Rust 1.88 in
release mode inside a container limited to two cores.
The host provides no huge pages, so the ring ran with \code{mlock}.
The machine also runs the deployed service, and the times include that
background load.
HTTP handling, JSON encoding of the response and the asynchronous write of
the receipt to the database are outside the measurement.

The receipt accounts for the larger part of the cost of a request.
For a 32-byte single-pool request the entropy path (ring read and generator)
takes about $10\us$ and the Ed25519 signature $28\us$, which is 74\% of the
total.
With ML-DSA-65 the signature is 99\% of the total, and signing takes 29
times as long as with Ed25519.
Verification, which is carried out by the client, changes by a smaller
factor: ML-DSA-65 verification takes 4.7 times as long as Ed25519
verification.
The ring hand-off contributes $0.1\%$.

Two rows reflect implementation choices.
Field multiplication in $\GF$ is a bit-serial loop of 128 iterations, about
$0.3\us$ per product, where a carry-less multiply instruction would take a
few nanoseconds; this accounts for the factor of six between sum-product and
the cascade on 4\,KiB inputs.
Polynomial evaluation is quadratic in the contribution length, since each
point is evaluated against each coefficient: at 4\,KiB per source it
performs about $1.3\times10^5$ products and takes 37\,ms, so that it is
suited to short contributions.
SHAKE-256 extraction runs at 340\,MiB/s, which is above the rate of the
connected sources.

\subsection{Credit on the deployed service}
\label{sec:additivity}

\begin{table}[tbp]
  \centering
  \small
  \begin{tabular}{@{}lcc@{}}
    \toprule
    Sources & $k$ (bits) & Quality \\
    \midrule
    TRNG, beacon                   & 420  & 94 \\
    \quad with cloud QPU           & 704  & 86 \\
    \quad with vacuum QRNG A       & 864  & 88 \\
    \quad with vacuum QRNG B       & 864  & 94 \\
    \quad with cloud QPU, Bell     & 1212 & 86 \\
    \quad with vacuum A, Bell      & 1372 & 88 \\
    \quad with vacuum B, Bell      & 1372 & 94 \\
    \bottomrule
  \end{tabular}
  \caption{Credited min-entropy and quality score on receipts of 32-byte
    multi-source requests against the deployed service. Bell denotes the
    Bell-test beacon, TRNG a hardware true random number generator, QPU a
    quantum processing unit, QRNG a quantum random number generator, A the
    ANU service and B the QiSpace service.}
  \label{tab:additivity}
\end{table}

The receipts of the deployed service reproduce Eqs.~\eqref{eq:gate}
and~\eqref{eq:draw}.
Table~\ref{tab:additivity} lists the credit for seven source sets.
The first set pairs a hardware generator with the public beacon:
Eq.~\eqref{eq:draw} gives $b = \lceil 416/6 \rceil = 70$ bytes and
$k = 420$.
Each larger set has $b = 64$, and the credit is the sum of $64 H_i$ rounded
down per source; the Bell-test beacon adds $\lfloor 64 \times 7.95 \rfloor =
508$ bits to each set it joins.
The three combiners returned identical credit for a fixed set, since the
credit depends on which sources contributed.
Their outputs for one fixed set differed pairwise in 49.2\% to 52.3\% of
bits.

The quality score followed the contributing stream with the lowest score.
Each set containing the cloud processor scored 86, each set containing
service A scored 88, and the remaining sets scored 94, independently of the
number of sources.

\subsection{Verification of the public beacon}

The beacon can be checked without credentials.
On 17 December 2026 we fetched the 1000 most recent pulses of the deployed
beacon (indices 1\,423\,121 to 1\,424\,120) and verified them with an
independent Python implementation of the canonical form.
The 1000 signatures verified against the published key, and the 999 chain
links matched the preceding output.
The median interval between pulses was 10.000\,s, and the shortest and
longest intervals were 4.7\,s and 14.6\,s.
The 64\,000 output bytes had a ones fraction of $0.5010$ ($1.5$ standard
deviations from one half), a byte-frequency $\chi^2$ of $251.7$ on 255
degrees of freedom, and a most-common-value estimate of $7.78$ bits per
byte, the value expected for uniform bytes at this sample size.
A pulse is 630 bytes of JSON; fetching one took 0.9\,ms at the median and
verifying one took $0.12$\,ms.
At the time of measurement the deployment signed with Ed25519.

\subsection{Encoded sampling on a superconducting processor}
\label{sec:qpueval}

\begin{table}[tbp]
  \centering
  \small
  \begin{tabular}{@{}lccc@{}}
    \toprule
    Code & Clean & Corrected & Dropped \\
    \midrule
    Surface, 45 qubits     & 38.8\% & 47.2\% & 14.0\% \\
    \quad uniform readout  & 6.3\%  & 43.8\% & 50.0\% \\
    Steane, 35 qubits      & 83.0\% & 17.0\% & 0 \\
    \quad uniform readout  & 12.5\% & 87.5\% & 0 \\
    \bottomrule
  \end{tabular}
  \caption{Syndrome classes of 500 block-shots per code (five blocks, 100
    shots, one job each) on the IQM Emerald processor, with the fractions
    that uniformly random readout would give. Each non-zero syndrome of the
    Steane code is a single-error syndrome, so the dropped class is empty.}
  \label{tab:qpu}
\end{table}

Table~\ref{tab:qpu} summarises two jobs on Emerald, a 54-qubit
superconducting processor of the company IQM, each with five code blocks and 100 shots.
The clean fraction is above the value for uniformly random readout in both
cases, 38.8\% compared with 6.3\% for the surface code and 83.0\% compared
with 12.5\% for the Steane code, so that the code structure is visible after
compilation and execution.
The surface-code blocks are larger and use a network of SWAP gates for the
logical
Hadamard, which is consistent with their lower clean fraction.

The Steane job prepares $|0\rangle_L$, so that its logical readout has a
known value and indicates the effect of the correction step.
Among clean blocks the logical value was the prepared one in 414 of 415
cases.
Among corrected blocks it was the prepared one in 61 of 85 cases (72\%),
which indicates that part of the flagged blocks carry errors of higher
weight than the single-qubit error assumed by the lookup.
For entropy collection this suggests discarding flagged blocks rather than
correcting them.
The surface-code job yields 430 accepted logical bits with a ones fraction
of $0.498 \pm 0.024$; its logical bit is random by design, and byte-level
statistics require a larger sample.

These numbers come from single jobs of 100 shots, with batches assembled as
described in Section~\ref{sec:notes}.
They indicate that the syndrome check discriminates on current hardware; an
estimate of a rate requires larger samples.

\paragraph{Author contributions.}
Z.G.\ designed and implemented the system, carried out the measurements and
the analysis, and wrote the manuscript.
A.L.\ supervised the project and reviewed the manuscript.
An AI language model (Claude, Anthropic) assisted, under the direction of
the authors, with drafting the text and Fig.~\ref{fig:overview}, with the
scripts for the component measurements and the beacon verification of
Section~\ref{sec:meas}, and with the analysis of the combiners in
Section~\ref{sec:msx}.
The authors reviewed these contributions and take responsibility for the
content.

\appendix
\lstset{basicstyle=\ttfamily\scriptsize, aboveskip=4pt, belowskip=4pt}

\section{Short usage examples}
\label{app:usage}

\subsection{HTTP}

A multi-source request names the sources and the combiner.
Host names are placeholders.

\begin{lstlisting}
curl -s -X POST https://ems.example/v1/entropy/multi \
  -H 'Content-Type: application/json' \
  -d '{"bytes": 32, "method": "cascade",
       "source_ids": ["curby_q_jila_001", "qispace_kds_001", "rdseed_local_001"],
       "application_id": "draw-2026-12"}'
\end{lstlisting}

The response contains the bytes and the receipt.
The values below are illustrative and the structure is exact.

\begin{lstlisting}
{ "bytes_hex": "3fa9c2...e71b",
  "receipt": {
    "request_id": "lr_mreq_5c1e...", "application_id": "draw-2026-12",
    "policy": "multi_source", "pool_id": "multi_source",
    "contributing_sources": ["curby_q_jila_001", "qispace_kds_001", "rdseed_local_001"],
    "quality_score": 91, "rct_pass": true, "apt_pass": true,
    "extractor_alg": "MSX-CASCADE-SHAKE256",
    "input_min_entropy_bits": 1244, "output_bytes": 32,
    "drbg_alg": "none (direct multi-source extract)",
    "timestamp_unix_ns": 1797531137620000000, "raw_entropy_stored": false,
    "signature_alg": "ML-DSA-65", "signature": "9a41...c07e" } }
\end{lstlisting}

The credit follows Eq.~\eqref{eq:gate} with 64 bytes per source:
$\lfloor 64\times7.95\rfloor + 64\times7.5 + 64\times4.0 = 1244$ bits
against a requirement of $32\times8+160 = 416$.

\subsection{Python client}

\begin{lstlisting}
from lightrider.entropy import EntropyClient, Policy, ExtractorMethod
cli = EntropyClient("https://ems.example")
cli.fetch_verifier()                      # pin the server key; verify every receipt
r = cli.get_bytes(32, policy=Policy.HIGHEST_QUALITY)
m = cli.request_multi(32, method=ExtractorMethod.CASCADE,
                      sources=["curby_q_jila_001", "qispace_kds_001", "rdseed_local_001"])
\end{lstlisting}

\subsection{Verifying a beacon pulse without the client library}

The canonical message is the JSON object with sorted keys, compact
separators and the signature field removed.

\begin{lstlisting}
import json, urllib.request
from cryptography.hazmat.primitives.asymmetric.ed25519 import Ed25519PublicKey
get = lambda p: json.load(urllib.request.urlopen("https://ems.example" + p))
key = Ed25519PublicKey.from_public_bytes(bytes.fromhex(get("/v1/pubkey")["public_key_hex"]))
pulse = get("/v1/beacon/latest")
sig = bytes.fromhex(pulse.pop("signature_hex"))
key.verify(sig, json.dumps(pulse, sort_keys=True, separators=(",", ":")).encode())
\end{lstlisting}

\subsection{Circuits on a quantum processor}

\begin{lstlisting}
from lightrider import Circuit, custom_gate, get_backend
@custom_gate(num_qubits=2)
def bell_pair(c, qubits, params):
    a, b = qubits
    c.h(a); c.cx(a, b)
circ = Circuit(3)
circ.append(bell_pair, [0, 1])
circ.cx(1, 2)
circ.measure_all()
backend = get_backend("iqm", endpoint="https://qpu.example", api_key="lr_...")
print(backend.run(circ, shots=1000).result().counts)
\end{lstlisting}

\end{document}